\documentclass[reprint,floatfix,amsmath,amssymb]{revtex4-2}
\usepackage{graphicx}
\usepackage{bm}
\usepackage{hyperref}
\hypersetup{colorlinks=true,linkcolor=blue,citecolor=blue,urlcolor=blue}

\begin{document}

\title{Accurate fermion nodes in diffusion Monte Carlo}
\author{M.~D.~Towler}
\email{mdt26@cantab.net}
\affiliation{Vallico Academy, via del Collegio 22, Vallico Sotto,
55021 Fabbriche di Vergemoli (LU), Italy}
\date{\today}

\begin{abstract}
Fixed-node diffusion Monte Carlo solves the stationary many-electron
Schr\"odinger equation to within the error of the nodal surface on which
a trial wave function changes sign. With a single determinant that error
is ten to seventeen millihartree per atom across the first row, an order
of magnitude worse than chemical accuracy. Reducing it below one
millihartree has hitherto required either large multideterminant
expansions or deep neural networks such as FermiNet and Psiformer,
carrying many hundreds of thousands or even millions of opaque weights
trained on multi-GPU supercomputers. Here I show that around a thousand
physically transparent parameters suffice to bring fixed-node energy
errors below one millihartree across every atom from beryllium to neon
and in representative covalent and weakly bound multireference dimers,
running on a laptop or a single workstation. Coupling the two spin
populations in a single $N\times N$ determinant of pair-dressed orbitals
breaks the artificial spin factorisation of Hartree-Fock theory, fusing
spurious nodal pockets to remove up to ninety-five per cent of the
nodal error, and tied valence-pair promotions remove most of the
remainder at little extra cost. Accurate fermion nodes in electronic
matter are thus governed by simple pair correlations rather than Kohn's
exponential wall.
\end{abstract}

\maketitle

\section{Introduction}
\label{sec:intro}

Diffusion Monte Carlo (DMC) projects out the ground-state component of a
trial wave function by evolving a population of $3N$-dimensional
electron configurations in imaginary time~\cite{foulkes2001,casino}.
Because a straightforward bosonic projection collapses onto the
symmetric ground state, fermionic antisymmetry is enforced through the
fixed-node approximation, forbidding walkers from crossing the
$(3N-1)$-dimensional nodal surface $\Psi({\bf R})=0$ on which the trial
wave function changes sign~\cite{towler2011}. Imaginary-time projection
eliminates every error in the trial amplitude inside each nodal cell,
leaving the fixed-node error as the sole uncontrolled electronic bias of
an all-electron calculation. For a single Slater-Jastrow determinant,
that residual error amounts to between $10$ and $17$~mHa per atom from
beryllium to neon with canonical Hartree-Fock orbitals~\cite{brown2007}
($10$ to $16$~mHa when the orbitals are re-optimised in variational
Monte Carlo alongside the Jastrow factor~\cite{toulouse2008}), roughly
six to ten times the $1.6$~mHa ($1$~kcal\,mol$^{-1}$) threshold of
chemical accuracy. In molecular benchmarks such as hydrogen-bonded
complexes, that fixed-node residual dominates the remaining
discrepancies between DMC and coupled-cluster interaction
energies~\cite{lambie2026}.

Two approaches are conventionally taken to reduce this error across the
periodic table. Configuration-interaction expansions in quantum
chemistry add determinants by the hundred or hundred thousand until
nearly degenerate configurations reshape the nodal
crossings~\cite{toulouse2008,seth2011,giner2013}, an approach whose
determinant count grows exponentially with system size. More recently,
deep neural-network ans\"atze have represented the entire wave function
through layers of learned many-body
features~\cite{pfau2020,vonglehn2023,gerard2022}. Such networks reach
within a millihartree of the non-relativistic ground-state energy across
the first-row atoms and small molecules, yet at an extraordinary cost in
parameters and computing hardware. The standard FermiNet benchmarks
carry around $700{,}000$ adjustable weights ($668{,}128$ for
four-electron LiH and $676{,}960$ for six-electron Li$_2$) trained
across eight datacentre V100 graphics processors~\cite{pfau2020} (later
architectural refinements train on a single graphics processor at
comparable parameter counts~\cite{gerard2022}). The large Psiformer
transformer architecture goes further, deploying some $6.4$~million
weights ($6{,}366{,}210$ on LiH and $6{,}399{,}234$ on Li$_2$) trained
on multi-GPU supercomputers of $16$ to $64$ A100 graphics
processors~\cite{vonglehn2023}. Employing neural architectures of
hundreds of thousands to millions of weights on supercomputer hardware
to describe systems of four to ten electrons invites an obvious physical
question, closely related to Kohn's ``exponential wall'' objection to
many-electron wave functions~\cite{kohn1999}. Kohn observed that a
generic function on $3N$-dimensional configuration space requires
exponentially many parameters to specify. In fixed-node DMC, stochastic
sampling and imaginary-time projection remove that burden from the wave
function's amplitude, concentrating the entire complexity question onto
the $(3N-1)$-dimensional nodal surface alone. Does an accurate fermionic
node in Coulomb matter genuinely possess irreducible high-dimensional
complexity, as combinatorial determinant expansions and heavily
parameterised neural networks implicitly assume, or is the neural
network merely an extravagant way of discovering a compact piece of
two-body physics that can be run on a laptop?

Asking where the Hartree-Fock node actually goes wrong points directly
to the compact answer. A spin-collinear Hartree-Fock determinant factors
into separate up-spin and down-spin determinants, $D_\uparrow({\bf
R}_\uparrow)\,D_\downarrow({\bf R}_\downarrow)$. Its nodal surface is
therefore the union of two independent sheets, $D_\uparrow=0$ and
$D_\downarrow=0$. In the four-electron beryllium atom, writing
$D_\uparrow=\phi_{1s}(r_1)\phi_{1s}(r_2)[g(r_2)-g(r_1)]$ with the
strictly monotonic radial ratio $g(r)=\phi_{2s}(r)/\phi_{1s}(r)$ of the
exact Hartree-Fock orbitals ($\phi_{1s}>0$) shows that
$(r_1-r_2)(r_3-r_4)=0$ constitutes the entire Hartree-Fock nodal set
(the one-electron radial zero of $\phi_{2s}$ is not itself a
many-electron node). Those two intersecting nodal hypersurfaces divide
$12$-dimensional configuration space into four nodal cells, whereas the
exact ground state of beryllium possesses only
two~\cite{bressanini2001,mitas2006}. Physically, exchanging a single
like-spin pair ($P_\uparrow$ or $P_\downarrow$) reverses the sign of
$\Psi$ and must cross a node, whereas a concerted double exchange
$P_\uparrow P_\downarrow$ maps the factor-sign sector $(+,+)$ onto
$(-,-)$, where $\Psi(P_\uparrow P_\downarrow{\bf R})=+\Psi({\bf R})$
carries the same total sign. Fermionic antisymmetry therefore permits a
continuous, node-free path along which up-spin and down-spin pairs
rearrange together, whereas the factorised product
$D_\uparrow D_\downarrow$ forbids it because both factors would have to
pass through zero, trapping walkers inside four disconnected cells and
raising the fixed-node energy by $10.2$~mHa.

Conventional coordinate backflow~\cite{lopezrios2006} replaces each
orbital argument ${\bf r}_i$ by a quasi-particle coordinate
${\bf q}_i({\bf R})={\bf r}_i+\boldsymbol{\xi}_i({\bf R})$ dependent on
all other electrons, while orbital-dependent
backflow~\cite{holzmann2019} couples a shared displacement vector to
orbital-specific gradient functions evaluated at the unshifted
coordinates. Although both constructions let opposite-spin electrons
bend each sheet, both retain the spin-factored product
$F({\bf R})=D_\uparrow({\bf R})\,D_\downarrow({\bf R})$, which imposes a
strict topological obstruction~\cite{mitas2006,bressanini2012}. For any
real, continuous ansatz of this spin-factored form with
$N_\uparrow,N_\downarrow\ge 2$ in which each factor $D_\sigma$ is odd
under exchanges within spin $\sigma$ and invariant under exchanges of
the opposite spin, applying the identity, $P_\uparrow$, $P_\downarrow$
and $P_\uparrow P_\downarrow$ to any non-nodal configuration populates
all four factor-sign sectors $(\pm,\pm)$. Because neither factor can
change sign along a path that avoids $F=0$, every spin-factored backflow
wave function remains trapped at a minimum of four nodal cells
regardless of functional flexibility (and whenever the coordinate map
${\bf R}\mapsto{\bf q}({\bf R})$ is a global diffeomorphism of
$\mathbb{R}^{3N}$, coordinate backflow preserves the entire cell count
and connectivity of the reference state unchanged). Retaining this
spin-factored obstruction, conventional coordinate backflow leaves
$9.25(6)$~mHa of fixed-node error on beryllium and $5.5(2)$~mHa on
neon~\cite{brown2007}, and spin-factored orbital-dependent backflow
still leaves $2.6$ to $7.7$~mHa across the first
row~\cite{holzmann2019}. Shifted-argument backflow orbitals
$\phi_p({\bf r}_i+\boldsymbol{\xi}_i)$ also carry an awkward
computational penalty, because evaluating the local kinetic energy
$-\tfrac{1}{2}\nabla^2\Psi/\Psi$ requires the full Cartesian Hessian of
second spatial derivatives of every basis orbital at displaced
positions.

Spin-pairing wave functions such as antisymmetrised geminal powers and
Pfaffians~\cite{casula2003,mitas2006,bajdich2006,bajdich2008} bypass
spin factorisation through pairing matrices, while neural-network
ans\"atze bypass it through hundreds of thousands to millions of learned
weights in many-electron orbitals~\cite{pfau2020} or dense $N\times N$
determinants~\cite{lin2023,vonglehn2023}. Here I combine two compact,
coordinate-unshifted structural ingredients inside an explicit orbital
representation. First, all $N$ electrons occupy a single $N\times N$
determinant whose off-diagonal spin blocks are populated by explicit
two-body functions coupling electrons of unlike spin, breaking the
four-cell topological barrier. Second, each orbital column carries its
own radial and multipolar response to surrounding electrons, evaluated
directly at the unshifted electron positions so that basis-orbital
Hessians never arise. Together, a single determinant of such dressed
orbitals restores two nodal cells in every system tested for domain
connectivity and eliminates between $83$ and $95$ per cent of the
Hartree-Fock fixed-node error ($81$ to $95$ per cent relative to
orbital-optimised Slater-Jastrow) across the first row.

What remains ($0.46$~mHa on beryllium and $1.1$ to $2.9$~mHa on boron
through neon) can be substantially reduced by explicitly mixing
near-degenerate valence pairs, prototypically the $2s^2\to 2p^2$
correlation in beryllium or $\sigma_g^2\to \sigma_u^2$ correlation in
covalent bonds. Because the single-determinant dressing already supplies
dynamic cross-spin nodal curvature, static pair correlation does not
require an independent multideterminant expansion. Promoting each
valence pair into symmetry-adapted dressed virtual columns of the same
$N\times N$ matrix while tying all $N-2$ spectator columns to the
reference determinant captures the static nodal shift using small minors
of the orbital-replacement matrix and no additional $N\times N$ matrix
inversions.

Sections~\ref{sec:ansatz} and~\ref{sec:pairs} formulate the dressed
determinant, its topological mechanism, tied valence-pair promotions and
exact spatial derivatives, and Sec.~\ref{sec:method} summarises its
implementation, variational optimisation and fixed-node DMC protocol in
the \textsc{casino} quantum Monte Carlo program~\cite{casino}.
Section~\ref{sec:node} examines the resulting nodal geometry directly in
beryllium. Sections~\ref{sec:atoms}, \ref{sec:cost}
and~\ref{sec:molecules} present fixed-node DMC benchmarks and
computational timings across the first-row atoms from beryllium to neon
and the diatomics LiH, Li$_2$ and Be$_2$, demonstrating sub-millihartree
fixed-node accuracy throughout from of order a thousand total
variational parameters ($590$ to $1{,}390$, Jastrow parameters included,
across Be--N, Ne and the dimers, rising to $2{,}348$ in open-shell O and
F), with full per-time-step DMC tables collected in
Appendix~\ref{app:ladders}.

\section{Single-determinant orbital dressing across spin}
\label{sec:ansatz}

For an $N$-electron system with fixed spin projection $S_z$, the trial
wave function takes the Slater-Jastrow form
\begin{equation}
\Psi({\bf R}) = e^{J({\bf R})} \sum_{a\ge 0} w_a \det C^{(a)}({\bf R}),
\qquad w_0 = 1 ,
\label{eq:psi}
\end{equation}
where ${\bf R}=({\bf r}_1,\dots,{\bf r}_N)$ collects the spatial
coordinates, $e^{J({\bf R})}$ is a positive symmetric Jastrow
correlation factor~\cite{drummond2004,lopezrios2012} that enforces the
electron-electron Kato cusp conditions without altering the nodal
surface, and each $C^{(a)}({\bf R})$ is an $N\times N$ matrix whose rows
label all $N$ electrons of both spins. The leading term $a=0$ is the
single dressed reference determinant; terms $a\ge 1$ carry the tied
valence-pair promotions introduced in Sec.~\ref{sec:pairs}.

Each column of $C^{(a)}$ is drawn from a common pool of dressed
one-electron columns indexed by $p$,
\begin{equation}
C_{ip} = \eta_p\,\delta_{\sigma_i\sigma_p}\,\phi_p({\bf r}_i)
+ \sum_f W_{fp}\,\Phi_f(i;{\bf R}) ,
\label{eq:col}
\end{equation}
where $\sigma_i\in\{\uparrow,\downarrow\}$ is the spin assigned to
electron $i$, $\phi_p({\bf r})$ is an occupied canonical Hartree-Fock
orbital of spin $\sigma_p$ (with $\eta_p=1$ for occupied reference
columns and $\eta_p=0$ for purely virtual pair-promotion columns), and
the sum over features $\Phi_f(i;{\bf R})$ constitutes the orbital
dressing. Each feature has an assigned row spin $\rho_f$, vanishing
unless $\sigma_i=\rho_f$, while its readout weights $W_{fp}$ may connect
it to columns of either spin. Ordering rows and columns by spin
partitions the reference matrix into four spin blocks,
\begin{align}
C^{(0)} &= \begin{pmatrix}
C_{\uparrow\uparrow} & C_{\uparrow\downarrow} \\
C_{\downarrow\uparrow} & C_{\downarrow\downarrow}
\end{pmatrix}, \nonumber\\
\det C^{(0)} &= \det C_{\uparrow\uparrow}\,
\det\!\bigl(C_{\downarrow\downarrow}
- C_{\downarrow\uparrow} C_{\uparrow\uparrow}^{-1} C_{\uparrow\downarrow}\bigr) ,
\label{eq:schur}
\end{align}
where the block-elimination identity holds wherever
$C_{\uparrow\uparrow}$ is invertible. When $W_{fp}=0$ whenever
$\rho_f\ne\sigma_p$, $C_{\uparrow\downarrow}=0$ and
$C_{\downarrow\uparrow}=0$, reducing $\det C^{(0)}$ to
$D_\uparrow D_\downarrow$; populating only one off-diagonal block
likewise leaves $C^{(0)}$ block-triangular and the node factorised. When
both $C_{\uparrow\downarrow}$ and $C_{\downarrow\uparrow}$ are non-zero
and couple to the null vector of $C_{\uparrow\uparrow}$, the
Schur-complement coupling
$-C_{\downarrow\uparrow}C_{\uparrow\uparrow}^{-1}C_{\uparrow\downarrow}$
diverges generically as $\det C_{\uparrow\uparrow}\to 0$, so that the
product $\det C_{\uparrow\uparrow}\,\det(C_{\downarrow\downarrow} -
C_{\downarrow\uparrow}C_{\uparrow\uparrow}^{-1}C_{\uparrow\downarrow})$
remains non-zero there and $\det C_{\uparrow\uparrow}=0$ ceases to be a
nodal surface of $\det C^{(0)}$. In the minimal algebraic model
$\det\bigl(\begin{smallmatrix}x & tz\\ t & y\end{smallmatrix}\bigr) =
xy - t^2 z$, any $t\ne 0$ converts the two intersecting planes $xy=0$
(four quadrants in $\mathbb{R}^3$) into the single smooth saddle
$z=xy/t^2$ separating space into two connected domains.

Two classes of feature $\Phi_f(i;{\bf R})$ appear in Eq.~(\ref{eq:col}).
The first consists of one-body atom-centred functions, short linear
combinations of Slater-type radial functions multiplying low-order real
solid harmonics about nucleus $A$, which allow orbital relaxation in the
presence of the dressing and provide one-body carriers for promoted
virtual columns. The second class, which performs the nodal work,
consists of spin-resolved two-body channels summed over partner
electrons $j$ of specified spin $\sigma_f$ associated with nuclear
centre $B$,
\begin{align}
\Phi_f(i;{\bf R}) &=
\delta_{\sigma_i\rho_f}
\sum_{\substack{j\ne i \\ \sigma_j=\sigma_f}}
\sum_{\mu,\nu,k} c^{\,f}_{\mu\nu k}\,
X_\mu(r_{iA})\,Y_\nu(r_{jB})\,u(r_{ij})^k
\nonumber\\
&\quad\times A_{T_f}({\bf r}_{iA},{\bf r}_{jB}),
\qquad u(r)=\frac{r}{1+\beta r} ,
\label{eq:pairfn}
\end{align}
where ${\bf r}_{iA}={\bf r}_i-{\bf R}_A$, $r_{ij}=|{\bf r}_i-{\bf r}_j|$,
and $\beta>0$ sets the inter-electronic range scale. Because
Eq.~(\ref{eq:pairfn}) sums symmetrically over all partners $j\ne i$ of
spin $\sigma_f$ with shared coefficients, exchanging the coordinates of
any two like-spin electrons ($P$) swaps their two matrix rows while
merely reordering the partner sum in every other row, ensuring the
permutation-equivariance relation $C^{(a)}(P{\bf R}) =
P_{\mathrm{row}}C^{(a)}({\bf R})$ and hence $\det C^{(a)}(P{\bf R}) =
-\det C^{(a)}({\bf R})$ despite every entry depending on all $N$
electrons. As in unrestricted Hartree-Fock theory, $\Psi$ remains an
exact eigenstate of $S_z$ while relaxing exact $S^2$ symmetry in
exchange for cross-spin nodal flexibility (in practice
$\langle\hat{S}^2\rangle$ deviates from its exact value by at most
$10^{-3}$ across all ground-state functions reported here).

In Eq.~(\ref{eq:pairfn}), $X_\mu(r_{iA})$ runs over the radial shells of
the occupied atomic orbitals together with a small set of supplementary
Slater-type radial functions, and $Y_\nu(r_{jB})$ runs over partner
radial functions including the constant $Y_0=1$. Powers of the Pad\'e
distance variable are restricted to $k\in\{0,2,3\}$; omitting $k=1$
keeps $\Phi_f$ twice continuously differentiable and free of linear
isotropic terms at $r_{ij}=0$ so that all electron-electron cusps remain
controlled exclusively by the Jastrow factor. Because
$u(r_{ij})^k\to\beta^{-k}$ at large separation, the constant partner
function $Y_0=1$ is multiplied by the $C^2$ quintic switching cutoff
$s(t)=1-10t^3+15t^4-6t^5$ in $t=(r_{jB}-r_0)/(r_1-r_0)$ ($0\le t\le 1$
between inner and outer valence radii $r_0$ and $r_1$, vanishing for
$r_{jB}\ge r_1$ with zero first and second derivatives at both
endpoints) so that distant spectator electrons decouple without
introducing discontinuities in the local kinetic energy.

Angular correlation between electron $i$ and partner $j$ enters through
eight polynomial contractions $A_T({\bf u},{\bf v})$ harmonic in each
vector separately ($\nabla_{\bf u}^2 A_T = \nabla_{\bf v}^2 A_T = 0$),
comprising four isotropic scalars ($L=0$, $s$-type overall column
character),
\begin{align}
A_0 &= 1, &
A_1 &= {\bf u}\!\cdot\!{\bf v}, \nonumber\\
A_2 &= ({\bf u}\!\cdot\!{\bf v})^2 - \tfrac{1}{3}u^2v^2, &
A_3 &= ({\bf u}\!\cdot\!{\bf v})^3 - \tfrac{3}{5}u^2v^2({\bf u}\!\cdot\!{\bf v}),
\label{eq:ang_s}
\end{align}
and four Cartesian vector components ($L=1$, $p$-type column character
along $c\in\{x,y,z\}$),
\begin{align}
A_{4,c} &= u_c, &
A_{5,c} &= v_c, \nonumber\\
A_{6,c} &= 3u_c({\bf u}\!\cdot\!{\bf v}) - u^2v_c, &
A_{7,c} &= 3v_c({\bf u}\!\cdot\!{\bf v}) - v^2u_c .
\label{eq:ang_p}
\end{align}
Subtracting the $u^2v^2$ trace terms removes lower-multipole
contamination ($A_\ell\propto u^\ell v^\ell P_\ell(\cos\theta)$ for
$\ell=1,2,3$), enabling rotationally scalar ($L=0$) channels to impart
$p$-, $d$- and $f$-wave angular correlation to each electron
individually. On each reference column $p$ of $C^{(0)}$, I fix the
readout weight $W_{fp}=1$ on that column's dedicated channels, removing
the multiplicative scale redundancy between $W_{fp}$ and the linear
variational coefficients $c^{\,f}_{\mu\nu k}$. In a spin-unrestricted
open-shell atom, keeping distinct channels for up and down row electrons
and for up and down partners yields four spin combinations per spatial
shell.

Comparison with coordinate backflow clarifies why Eq.~(\ref{eq:col}) is
simultaneously richer and cheaper to differentiate. Evaluating the
Laplacian of an unexpanded coordinate-shifted orbital
$\phi_p({\bf r}_i+\boldsymbol{\xi}_i)$ requires the second-derivative
Hessian $\nabla\nabla\phi_p$ at displaced positions, while its
first-order expansion $\phi_p({\bf r}_i)+\boldsymbol{\xi}_i({\bf
R})\!\cdot\!\nabla\phi_p({\bf r}_i)$ couples only dipolar gradients and
places zeros throughout the opposite-spin blocks. Equation~(\ref{eq:col})
gives every column independent radial and multipolar responses, fills
the opposite-spin blocks, and evaluates $\phi_p({\bf r}_i)$ and its
derivatives strictly at ${\bf r}_i$.

Preserving exact electron-nucleus Kato cusps across the full determinant
requires controlling both row and partner coordinates as an electron
approaches any nucleus, while keeping the electron-nucleus Jastrow terms
cuspless. At feature centre $A$, occupied atomic $s$-shell radial
functions carry the exact nuclear cusp $X'_\mu(0)=-Z_A X_\mu(0)$,
supplementary $s$-wave row primitives take the cuspless form
$r_{iA}^2 e^{-\zeta r_{iA}}$ ($X_\mu(0)=X'_\mu(0)=0$), and
$e^{-\zeta r_{iA}}$ primitives enter only $p$-wave channels whose
spherical average vanishes at $r_{iA}=0$. Every partner radial function
uses either $Y_0=1$ or $(1+\zeta r_{jB})e^{-\zeta r_{jB}}$, satisfying
$Y'_\nu(0)=0$ identically so that partner sums contribute zero
spherical-average radial derivative when electron $j$ approaches nucleus
$B$. Finally, in a polyatomic system a feature centred on nucleus $A$
has non-zero amplitude at other nuclei $B'\ne A$, and is therefore
multiplied by the nuclear cusp-damping product
\begin{equation}
\Gamma_A({\bf r}_i) = \prod_{B'\ne A}
\bigl(1 - Z_{B'}\,r_{iB'}\,e^{-\gamma_{B'} r_{iB'}}\bigr) .
\label{eq:molcusp}
\end{equation}
Here $Z_{B'}$ is the nuclear charge and $\gamma_{B'}>Z_{B'}/e$ a
short-range inverse length. Each factor equals one at nucleus $B'$, has
radial derivative $-Z_{B'}$ there to impose the spherical-average
nuclear cusp on the row coordinate of a feature smooth at $B'$, and
satisfies $\min_{r\ge 0}(1-Z_{B'} r e^{-\gamma_{B'} r}) =
1 - Z_{B'}/(e\gamma_{B'}) > 0$ so that $\Gamma_A$ cannot introduce
spurious spherical zeros.

\section{Tied valence-pair promotions and exact derivatives}
\label{sec:pairs}

Although a single dressed determinant can remove the cross-spin
topological error, a doubly occupied valence shell near a low-lying
empty shell still exhibits static two-electron correlation, such as the
$2s^2\to 2p^2$ near-degeneracy across the first row or $\sigma_g^2\to
\sigma_u^2,\pi_u^2$ correlation across a covalent bond. Attempting to
force static pair mixing entirely into a single determinant demands much
larger expansions in Eq.~(\ref{eq:pairfn}), whereas adding one coherent
pair-promoted determinant amplitude per valence pair shifts the nodal
crossings directly with minimal parameters.

Consider a doubly occupied valence shell whose opposite-spin electrons
occupy columns $p{\uparrow}$ and $p{\downarrow}$ of $C^{(0)}$. A valence
pair term generates excited matrices $C^{(a)}$ ($a\ge 1$) by replacing
only those two columns with a symmetry-adapted pair of dressed virtual
columns ($\eta_{p'}=0$ in Eq.~(\ref{eq:col})), built as linear
combinations of the existing feature pool $\Phi_f$ with new readout
weights $W_{fp'}$, while leaving all remaining $N-2$ columns identical
to those of $C^{(0)}$.

Two economies make this construction nearly free in both parameters and
operations.
\begin{enumerate}
\item \emph{Single-inverse evaluation and exact low-rank derivatives.}
The feature pool $\Phi_f(i;{\bf R})$ is evaluated once per configuration
regardless of the number of determinants. Promoting $q$ pairs replaces
$2q$ columns $Q=(p_1,\dots,p_{2q})$ of $C^{(0)}$ by the $N\times 2q$
virtual matrix $V$, writing $C^{(a)} = C^{(0)} + (V - C^{(0)}E_Q)
E_Q^{\mathsf{T}}$ with column-selection matrix $E_Q$. The matrix
determinant lemma reduces $\det C^{(a)}$ to a $2q\times 2q$ minor of the
projected matrix $X = [C^{(0)}]^{-1}V$ ($M^{(a)} = E_Q^{\mathsf{T}}X$)
using the single $N\times N$ inverse $[C^{(0)}]^{-1}$; for one pair
($q=1$),
\begin{align}
\det C^{(a)} &= D_0\,\det\!\begin{pmatrix}
M_{p_1 p'_1} & M_{p_1 p'_2} \\
M_{p_2 p'_1} & M_{p_2 p'_2}
\end{pmatrix}, \nonumber\\
M_{pq'} &= \sum_{i=1}^N [C^{(0)}]^{-1}_{pi}\,C_{iq'} ,
\label{eq:minor2}
\end{align}
where $D_0=\det C^{(0)}$. Simultaneously promoting two pairs ($q=2$, as
in Be$_2$) gives a $4\times 4$ matrix $M^{(a)}$ whose off-diagonal
$2\times 2$ blocks capture cross-pair projections onto the other pair's
reference columns, factoring into a product of two $2\times 2$
determinants only in the separated-fragment limit.

Exact spatial gradients and Laplacians for the kinetic energy follow
from the same single inverse without differentiating $[C^{(0)}]^{-1}$
explicitly. For any single-electron Cartesian coordinate $\kappa$, the
derivative matrices $\partial_\kappa C^{(0)}$ and
$\partial_\kappa^2 C^{(0)}$ carry both the direct row derivative of the
moved electron and its partner-sum contributions to every other row;
defining $A_\kappa = [C^{(0)}]^{-1}\partial_\kappa C^{(0)}$, Jacobi's
identity gives
\begin{align}
\frac{\partial_\kappa D_0}{D_0} &= \operatorname{tr} A_\kappa , \nonumber\\
\frac{\partial_\kappa^2 D_0}{D_0} &=
\operatorname{tr}\!\bigl([C^{(0)}]^{-1}\partial_\kappa^2 C^{(0)}\bigr)
- \operatorname{tr}(A_\kappa^2) + (\operatorname{tr} A_\kappa)^2 ,
\label{eq:jacobi}
\end{align}
while differentiating $C^{(0)}X = V$ yields
\begin{align}
\partial_\kappa X &= [C^{(0)}]^{-1}\!\bigl(\partial_\kappa V - (\partial_\kappa C^{(0)})X\bigr),
\nonumber\\
\partial_\kappa^2 X &= [C^{(0)}]^{-1}\!\bigl[\partial_\kappa^2 V - (\partial_\kappa^2 C^{(0)})X
\nonumber\\
&\quad - 2(\partial_\kappa C^{(0)})\,\partial_\kappa X\bigr] ,
\label{eq:xderiv}
\end{align}
from which $\partial_\kappa M^{(a)} = E_Q^{\mathsf{T}}\partial_\kappa X$
and $\partial_\kappa^2 M^{(a)} = E_Q^{\mathsf{T}}\partial_\kappa^2 X$
are read off from the $2q$ replaced rows. Differentiating the polynomial
minor $m_a=\det M^{(a)}$ directly inside $D_a = D_0 m_a$ and summing
amplitudes $F=\sum_{a\ge 0} w_a D_a$ before forming
$\partial_\kappa F/F$ and $\partial_\kappa^2 F/F$ avoids division by
$m_a$ whenever an excited minor vanishes. Conversely, writing
$F=D_0(1+\sum_{a\ge 1} w_a m_a)$ away from $D_0=0$ does not constrain
$F$ to vanish on $D_0=0$, because $m_a$ diverges as $O(D_0^{-1})$ there
to shift the nodal surface; whenever an excited term $|w_a D_a|$ exceeds
$|D_0|$ near $D_0\approx 0$, factorising that largest-magnitude
determinant as the reference pivot avoids the artificial reference
singularity without losing precision.
\item \emph{Tied spectator dressing.} Allowing every excited determinant
to optimise an independent $N\times N$ dressing of its $N-2$ unpromoted
columns adds tens to hundreds of parameters with no measurable
fixed-node benefit: on beryllium, tying the spectator columns to
$C^{(0)}$ adds only $7$ parameters ($590$ in total against $583$ for the
single dressed determinant) and yields a fixed-node energy
indistinguishable from a freely dressed four-determinant expansion of
$632$ parameters, the two differing by $0.01(2)$~mHa.
\end{enumerate}

Pair promotions follow a systematic valence shell prescription. Core
$1s$ shells, whose orbital binding energy $|\varepsilon_{1s}|$ exceeds
the valence binding scale by more than a factor of five, receive no
promotions. Each doubly occupied valence orbital receives one
symmetry-adapted promotion set: in atoms, $2s^2$ promotes into three
dressed $p'^2$ pair configurations ($x,y,z$ components tied to one
weight $w$, exactly by spherical symmetry in Be and N and as a
rotational-symmetry constraint in B and C, so that $\sum_c
p'_c(i;{\bf R})p'_c(j;{\bf R})$ forms a rotationally scalar contraction,
giving four determinants across beryllium to nitrogen; where a
majority-spin $2p_m$ column is already occupied, antisymmetry within the
determinant projects the promoted $p'_m$ column onto its complement
outside $2p_m$, capturing the semi-internal $2s^2\to 2p_m p'_m$
excitation automatically). Once the $2p$ shell acquires doubly occupied
orbitals, each $2p_m^2$ pair promotes into dressed $s'^2$ and $p'^2$
virtual pairs, yielding $1+3+3+9=16$ determinants in closed-shell neon.
In the open $2p$ shells of oxygen and fluorine, augmenting those
diagonal pair promotions (plus $2p_m^2\to d'^2$ in the unrestricted
basis) with semi-internal $2s$--$2p$ promotions coupled through $d'$
virtuals and unlike-orbital $2p_m 2p_{m'}$ singlet pair promotions gives
$37$ determinants on oxygen and $52$ on fluorine. Along a diatomic bond
axis, each valence $\sigma$ bond or lone pair promotes into one
$\sigma'$ and two degenerate $\pi'$ virtual pairs, giving $4$
determinants for a single valence pair (LiH, Li$_2$) and $4\times 4=16$
determinants for the product of two lone pairs in Be$_2$.

\section{Computational details}
\label{sec:method}

Atomic reference orbitals were taken from tabulated Roothaan-Hartree-Fock
Slater-type expansions~\cite{bunge1993} with exact nuclear $s$-wave
cusps imposed on the occupied $s$ shells. Molecular reference orbitals
were generated from all-electron Gaussian Hartree-Fock calculations
using uncontracted \texttt{cc-pV5Z} primitives ($l\le 4$) augmented with
the tight core-valence shells of \texttt{cc-pCVQZ} on Li and Be
(contracted \texttt{aug-cc-pV5Z} on H, and one additional tight $s,p$
and even-tempered diffuse/polarisation layer on Be$_2$), reproducing
numerical two-dimensional Hartree-Fock energies within $0.02$~mHa;
smooth nuclear cusp corrections~\cite{ma2005} were applied to all
Gaussian molecular orbitals. Standard polynomial-Pad\'e Jastrow factors
comprising electron-electron, cuspless electron-nucleus and
electron-electron-nucleus terms~\cite{drummond2004,lopezrios2012} ($35$
to $116$ parameters, included in all quoted parameter counts) were used
throughout. In molecules, outer electron-nucleus and electron-electron
cutoffs were fixed at $99.9$~per cent quantiles of the Hartree-Fock
variational Monte Carlo (VMC) distribution to exclude spurious
local-energy pockets when an electron wanders far from the nuclei.
All active Jastrow, dressing and pair-promotion parameters were
optimised simultaneously in VMC by energy minimisation using accelerated
stochastic reconfiguration (\textsc{spring})~\cite{goldshlager2024}.

All pair-promoted atomic DMC energies from beryllium to neon and all
molecular DMC energies ($K=1$ and pair-promoted alike) were computed in
\textsc{casino}~\cite{casino} with the trial wave function held strictly
fixed, using
electron-by-electron drift-diffusion-acceptance moves~\cite{umrigar1993}
and size-consistent lower local-energy branching limits~\cite{zen2016}
(supplemented by a two-sided branching check~\cite{umrigar1993} on neon)
controlled by the time-step-scaled window parameter
$\alpha\in\{0.2,1.0\}$, which bounds branching weights where
$|E_{\mathrm{L}}-E_{\mathrm{T}}|$ spikes near nodes. Wave functions were
walked at both a tight ($\alpha=0.2$) and a wide ($\alpha=1.0$)
branching window across time steps $\tau\in\{0.002,0.001,0.0005\}$~a.u.\
($\tau\in\{0.002,0.001\}$~a.u.\ on pair-promoted beryllium and spin-tied
oxygen; $\tau\in\{0.004,0.002,0.001\}$~a.u.\ in molecules) and linearly
extrapolated to $\tau\to 0$. Across all seven atoms, the narrow and wide
branching windows agree at zero time step with a pooled difference of
$-0.025(18)$~mHa ($\chi^2=2.1$ on $6$ degrees of freedom), and the two
extrapolated intercepts are averaged in summary comparisons, with full
per-step tables provided in Appendix~\ref{app:ladders}. Uncertainties
represent one standard error, taken conservatively as the larger of the
reblocked within-population error and the inter-population scatter
across independent walker ensembles. The quoted uncertainties do not
include uncertainty in the empirical reference energies or in the chosen
time-step extrapolation model. The single-determinant ($K=1$) and
spin-tied capped atomic diagnostic controls were walked using an
auxiliary configuration-move implementation of the same trial functions
under symmetric local-energy branching
limits~\cite{umrigar1993,zen2016}.

Reference non-relativistic Born-Oppenheimer energies are known to
microhartree precision for Be, B and C from explicitly correlated
Gaussian expansions~\cite{puchalski2013,puchalski2015,strasburger2019},
to sub-microhartree accuracy for LiH at $R=3.015$~bohr
($-8.0705473$~Ha)~\cite{tung2011}, to $0.01$~mHa for Li$_2$ at
$R=5.051$~bohr ($-14.99493(1)$~Ha, combining twice the exact lithium
atomic energy~\cite{puchalski2006} with the spectroscopic well depth of
$8516.78$~cm$^{-1}$~\cite{leroy2009}), and to $0.01$~mHa for Be$_2$ at
$R=4.75$~bohr ($-29.338901(10)$~Ha, combining twice the exact atomic
energy with the interaction energy of $919.2(2.2)$~cm$^{-1}$ from
valence full configuration interaction plus coupled-cluster core
corrections)~\cite{lesiuk2019}. For N, O, F and Ne, empirical reference
estimates derived from experimental ionisation sums corrected for
relativistic and finite-mass effects are tabulated to four decimal
places~\cite{chakravorty1993} ($\pm 0.05$~mHa rounding, not an
uncertainty bound; a subsequent re-analysis~\cite{chakravorty1996,giner2016}
shifts N, O, F and Ne by $-0.1$, $-0.1$, $-0.2$ and $-0.7$~mHa, and the
standard values of Ref.~\cite{chakravorty1993} are retained in
Table~\ref{tab:lit} so that all published QMC and neural-network
benchmarks stand on an identical baseline).

\section{Geometry and topology of the dressed nodal surface}
\label{sec:node}

\begin{figure*}[t]
\centering
\includegraphics[width=\textwidth]{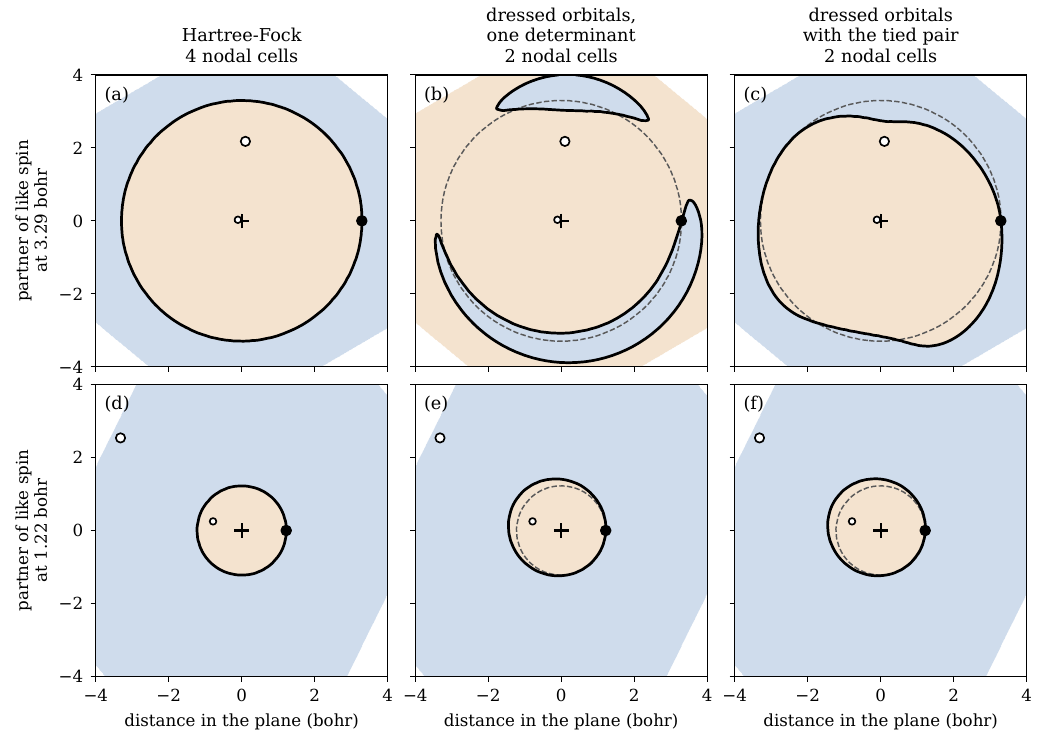}
\caption{Planar cross-sections of the beryllium nodal surface seen by
one moving electron when the other three are held fixed, plotted in the
plane passing through the nucleus (cross), the fixed electron of like
spin (filled circle) and one fixed electron of opposite spin (large open
circle; the small open circle marks the projection of the fourth
electron). Sand and blue regions denote opposite signs of $\Psi$,
separated by the nodal contour (heavy curve). (a) Canonical
Hartree-Fock node: an exact sphere of radius $r=3.29$~bohr through the
like-spin partner, completely insensitive to the opposite-spin
electrons and dividing $12$-dimensional configuration space into four
nodal cells. (b) Single dressed determinant ($583$ parameters): the
surface still passes through the like-spin coalescence point as Pauli
antisymmetry requires, but bends strongly towards the opposite-spin
electron and opens connections consistent with the two-cell topology
found in the $12$-dimensional domain-connectivity tests, leaving
$0.46(1)$~mHa of fixed-node error. (c) Adding the tied $2s^2\to p'^2$
pair promotion ($590$ parameters) reshapes and re-closes the contour in
this outer valence plane while maintaining two global nodal cells in
$12$ dimensions, reducing the fixed-node error to $-0.01(2)$~mHa.
(d)--(f) A second configuration at the inner edge of the valence shell
($r=1.22$~bohr), where dressing shifts the contour outward by up to
$0.2$~bohr and the pair promotion leaves it visually unchanged. White
corners lie outside the $8$-bohr plotting cube.}
\label{fig:nodes}
\end{figure*}

Before turning to energy tables across the row, Fig.~\ref{fig:nodes}
displays directly what dressing and pair promotion do to a nodal surface
in three-dimensional space. Fixing three electrons of beryllium defines
a two-dimensional nodal surface obtained from the $11$-dimensional nodal
hypersurface seen by the fourth electron, from which the plotting plane
cuts a one-dimensional contour. In Hartree-Fock theory
[Fig.~\ref{fig:nodes}(a)], that surface is a rigid sphere centred on the
nucleus and passing through the held like-spin electron, indifferent to
where the two opposite-spin electrons sit.

Switching on the cross-spin dressing inside a single determinant
[Fig.~\ref{fig:nodes}(b)] alters the topology qualitatively. Antisymmetry
still pins the surface to the like-spin partner, yet the off-diagonal
spin blocks deform the sheet around the opposite-spin valence electron
and open a neck through the Hartree-Fock sphere. Conversely, a single
two-dimensional cross-section can neither certify nor refute global
connectivity: in Fig.~\ref{fig:nodes}(c) the pair promotion re-closes
the loop within that outer valence plane (just as slicing the smooth
saddle $z=xy/t^2$ at fixed $z\ne 0$ yields disconnected hyperbolas
even though the full three-dimensional surface separates just two
domains), so global topology must be tested in full $3N$-dimensional
configuration space. Direct cell-connectivity tests over $2{,}000$
VMC-sampled configurations were consistent with four Hartree-Fock nodal
cells and two cells for every tested dressed single-determinant and
pair-promoted wave function in Be, F, Ne and LiH.

Remarkably little geometric motion is required once the topology heals.
Away from a nodal crossing, a perturbation $\delta F$ displaces the zero
set normally by $\delta n = -\delta F/|\nabla_{\bf R} F|$, whereas at
the Hartree-Fock crossing $\nabla_{\bf R}(D_\uparrow D_\downarrow)=0$
even a modest off-diagonal coupling reconnects previously isolated
cells. Across eight representative configurations of beryllium, the
median normal displacement of the nodal surface from Hartree-Fock to the
dressed determinant is just $0.23$~bohr in the valence region and
$0.07$~bohr inside the $1s$ core ($r<0.81$~bohr), dropping the
fixed-node error more than twenty-fold from $10.19(1)$ to
$0.462(9)$~mHa. Adding the seven-parameter $2s^2\to p'^2$ pair promotion
leaves the core node virtually untouched (median shift $0.0018$~bohr)
while displacing the valence surface by a median $0.075$~bohr to
extinguish the remaining $0.46$~mHa error.

\section{First-row atoms: beryllium to neon}
\label{sec:atoms}

\begin{table*}[t]
\caption{Fixed-node DMC energies above reference (in mHa; reference
energies from Table~\ref{tab:lit}) across the
first-row atoms, separating the effect of single-determinant orbital
dressing (``dressed'', $K=1$ determinant) from tied valence-pair
promotions (``+ pairs'', $K$ determinants; total variational parameter
counts include Jastrow parameters). Narrow ($\alpha=0.2$) and wide
($\alpha=1.0$) branching-window readings under the size-consistent lower
cut appear side by side as $a$ / $b$ (for neon's pair wave function, the
standard two-sided cut at $\alpha=0.2$ and the lower cut at
$\alpha=1.0$); $\tau=0$ denotes linear extrapolation to zero time step,
while $K=1$ entries at $\tau=0.002$~a.u.\ are unextrapolated finite-step
controls ($K=1$ and spin-tied capped rows use the configuration-move
control walk of Sec.~\ref{sec:method}). On carbon the $K=1$ function retains $d$ and $f$ radial
channels omitted from the $s,p$-only pair wave function.}
\label{tab:atoms}
\begin{ruledtabular}
\begin{tabular}{llrrll}
atom & trial form & parameters & dets ($K$) & above ref.\ (mHa) & $\tau$ (a.u.) \\
\hline
Be & dressed ($K=1$)               &   583 &  1 & $0.462(13)$ / $0.463(11)$   & $0$ \\
   & + pair                        &   590 &  4 & $-0.012(22)$ / $-0.001(28)$ & $0$ \\
\hline
B  & dressed ($K=1$)               & 1,357 &  1 & $1.737(63)$ / $1.570(70)$   & $0.002$ \\
   & + pair                        & 1,390 &  4 & $0.097(27)$ / $0.120(24)$   & $0$ \\
\hline
C  & dressed ($K=1$)               & 1,597 &  1 & $2.335(85)$ / $2.305(68)$   & $0$ \\
   & + pair                        & 1,390 &  4 & $0.170(30)$ / $0.205(34)$   & $0$ \\
\hline
N  & dressed ($K=1$)               & 1,357 &  1 & $1.175(70)$ / $1.101(80)$   & $0.002$ \\
   & + pair                        & 1,390 &  4 & $0.264(33)$ / $0.324(40)$   & $0$ \\
\hline
O  & dressed ($K=1$)               & 1,947 &  1 & $2.437(89)$ / $2.577(119)$  & $0.002$ \\
   & + pairs (spin-tied cap)       & 1,200 &  9 & $1.898(268)$ / $1.497(278)$ & $0$ \\
   & + pairs (spin-unrestricted)   & 2,348 & 37 & $0.744(47)$ / $0.699(45)$   & $0$ \\
\hline
F  & dressed ($K=1$)               & 1,947 &  1 & $2.927(119)$ / $2.955(188)$ & $0.002$ \\
   & + pairs (spin-tied cap)       & 1,205 & 42 & $1.613(118)$ / $1.901(141)$ & $0$ \\
   & + pairs (spin-unrestricted)   & 2,348 & 52 & $0.882(47)$ / $0.942(50)$   & $0$ \\
\hline
Ne & dressed ($K=1$)               &   981 &  1 & $2.05(15)$ / $1.95(15)$     & $0$ \\
   & + pairs ($2s,2p\to s',p'$)    & 1,138 & 16 & $0.684(51)$ / $0.726(51)$   & $0$ \\
\end{tabular}
\end{ruledtabular}
\end{table*}

\begin{table*}[t]
\caption{Energy errors (in mHa above the reference energies of the
second column~\cite{puchalski2013,puchalski2015,strasburger2019,chakravorty1993};
empirical estimates for N, O, F and Ne from Ref.~\cite{chakravorty1993}
carry four decimal places, $\pm 0.05$~mHa rounding, kept unaltered so
all series stand on the same reference) across published wave-function
families: single-determinant Slater-Jastrow DMC with optimised orbitals
(SJ, $\tau=0.01$~a.u.\ for Be--F; $\tau\to 0$ for Ne)~\cite{toulouse2008},
single-determinant inhomogeneous coordinate backflow
(SJ-BF)~\cite{brown2007}, single-determinant orbital-dependent
backflow (OBF, $58$ to $67$ backflow parameters)~\cite{holzmann2019},
multideterminant backflow ($50$ to $100$ configuration state functions,
CSFs, symmetry-adapted combinations of determinants carrying $\sim 310$
to $360$ total parameters)~\cite{seth2011}, deep neural-network VMC
(FermiNet, $\sim 7\times 10^5$ weights)~\cite{pfau2020}, FermiNet-guided
DMC~\cite{wilson2021}, and the present dressed determinant with tied
valence-pair promotions (mean of both branching windows extrapolated to
$\tau\to 0$).}
\label{tab:lit}
\begin{ruledtabular}
\begin{tabular}{lllllllllr}
atom & reference (Ha) & SJ & SJ-BF & OBF & 50--100 CSF & FermiNet & FermiNet & present & params \\
 & & DMC & DMC & DMC & + BF DMC & VMC & DMC & DMC & \\
\hline
Be & $-14.6673565$ & $10.19(1)$ & $9.25(6)$ & $2.56(9)$  & $0.050(7)$ & $0.03(3)$ & $0.02(2)$ & $-0.01(2)$ & 590 \\
B  & $-24.6538681$ & $13.97(2)$ & $8.39(9)$ & $5.47(24)$ & $0.08(3)$  & $0.17(3)$ & $0.03(9)$ & $0.11(2)$  & 1,390 \\
C  & $-37.844906$  & $15.25(4)$ & $7.82(8)$ & $6.95(20)$ & $0.45(6)$  & $0.20(5)$ & $0.19(7)$ & $0.19(2)$  & 1,390 \\
N  & $-54.5892$    & $13.33(4)$ & $6.5(2)$  & $5.54(18)$ & $0.53(8)$  & $0.38(6)$ & $0.1(5)$  & $0.29(3)$  & 1,390 \\
O  & $-75.0673$    & $15.43(7)$ & $8.9(2)$  & $7.49(10)$ & $1.9(1)$   & $0.75(7)$ & $0.6(3)$  & $0.72(3)$  & 2,348 \\
F  & $-99.7339$    & $15.63(5)$ & $9.1(2)$  & $7.73(14)$ & $2.1(1)$   & $1.0(1)$  & $0.7(5)$  & $0.91(3)$  & 2,348 \\
Ne & $-128.9376$   & $14.14(3)$ & $5.5(2)$  & $6.31(28)$ & $1.0(1)$   & $1.0(1)$  & $0.6(3)$  & $0.71(4)$  & 1,138 \\
\end{tabular}
\end{ruledtabular}
\end{table*}

\begin{figure*}[t]
\centering
\includegraphics[width=0.78\textwidth]{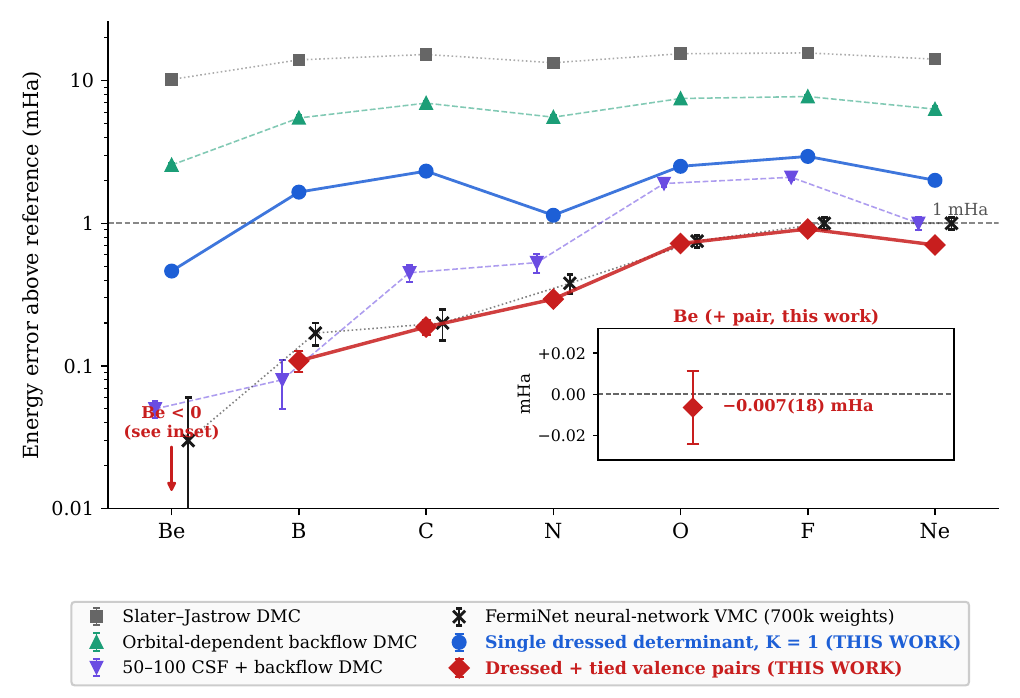}
\caption{Fixed-node energy error relative to the non-relativistic
ground-state reference energies of Table~\ref{tab:lit} across the
first-row atoms on a logarithmic scale, showing the single dressed
determinant ($K=1$, blue circles; $\tau=0.002$~a.u.\ on B, N, O and F,
$\tau\to 0$ on Be, C and Ne) and the dressed determinant with tied
valence-pair promotions (red diamonds, $\tau\to 0$) of this work.
Published benchmarks shown for comparison are single-determinant
Slater-Jastrow DMC (grey squares), single-determinant orbital-dependent
backflow~\cite{holzmann2019} (green upward triangles), $50$ to $100$~CSF
backflow expansions~\cite{seth2011} (purple downward triangles) and
$700{,}000$-weight FermiNet neural-network VMC~\cite{pfau2020} (black
crosses). The horizontal rule marks $1$~mHa, and the linear-scale inset
shows the beryllium pair-promoted result, $-0.007(18)$~mHa, which is
consistent with zero. The pair-promoted energies of this work (red
diamonds) lie below every other curve across the row except at a single
point, boron, where the energy stands slightly above the $50$ to
$100$~CSF backflow value ($0.11(2)$ against $0.08(3)$~mHa, within one
combined standard error), and lie below the FermiNet neural-network VMC
results for every atom (FermiNet-guided DMC, Table~\ref{tab:lit}, is
statistically indistinguishable from the red diamonds at every atom,
with $\pm 0.09$ to $\pm 0.5$~mHa uncertainties up to seventeen times
larger that cross zero on B and N and are omitted from the logarithmic
scale for clarity).}
\label{fig:row}
\end{figure*}

Tables~\ref{tab:atoms} and~\ref{tab:lit} and Fig.~\ref{fig:row} trace
the fixed-node error across the entire first row from beryllium ($Z=4$)
to neon ($Z=10$). Even before any pair promotion is introduced, a single
dressed determinant ($K=1$) reduces the $10$ to $17$~mHa error of
Hartree-Fock nodes to $0.46$~mHa on beryllium and between $1.1$ and
$2.9$~mHa on boron through neon. Compared, for each atom, with the more
accurate of single-determinant inhomogeneous backflow~\cite{brown2007}
and orbital-dependent backflow~\cite{holzmann2019}, the single dressed
determinant lowers the reported single-determinant residual by a factor
of $2.6$ to $5.5$ on every atom, demonstrating the gain from combining
orbital-specific multipolar channels with cross-spin matrix blocks.

Adding one tied valence-pair promotion per valence pair extinguishes
nearly all of the remaining error across the first half of the row:
$-0.007(18)$~mHa on beryllium ($590$ parameters), $0.109(18)$~mHa on
boron, $0.187(23)$~mHa on carbon and $0.294(26)$~mHa on nitrogen
($1{,}390$ parameters each, retaining $s$ and $p$ radial channels alone,
which differs from retaining $d$ and $f$ channels by less than
$0.06$~mHa on boron and nitrogen). Across these four atoms, $\sim 10^3$
parameters match or outperform $50$-CSF backflow
expansions~\cite{seth2011} (cutting the residual error roughly in half
on carbon and nitrogen) and match or improve upon $700{,}000$-weight
FermiNet VMC~\cite{pfau2020}. In comparing DMC with neural-network VMC,
for any admissible trial state $\Psi$ the variational residual splits
into $E_{\mathrm{V}}[\Psi]-E_0 = (E_{\mathrm{V}}[\Psi]-E_{\mathrm{FN}}[\Psi])
+ (E_{\mathrm{FN}}[\Psi]-E_0)$, so a VMC energy error sums remaining
interior amplitude error with the fixed-node error and upper-bounds the
latter, whereas DMC projects out the interior amplitude and isolates
$E_{\mathrm{FN}}-E_0$ directly. Projecting FermiNet's nodes directly in
fixed-node DMC~\cite{wilson2021} yields the eighth column of
Table~\ref{tab:lit}, statistically indistinguishable from the present
DMC column on every atom from beryllium to neon (later neural-network
refinements lower VMC residuals on O, F and Ne to $0.3$, $0.2$ and
$<0.1$~mHa~\cite{gerard2022}); reaching sub-millihartree accuracy in DMC
requires only a compact $(3N-1)$-dimensional nodal boundary rather than
an explicit $700{,}000$-parameter representation of the $3N$-dimensional
amplitude.

From oxygen onwards, doubly occupied $2p$ orbitals appear alongside the
$2s^2$ shell, introducing intra-shell pair correlations and sharper spin
polarisation between majority- and minority-spin valence manifolds. Two
diagnostic lessons emerge here. First, early trials combined an
$s,p$-only radial basis, spin-pooled valence coefficients and shared
readout weights to hold oxygen and fluorine near $1{,}200$ parameters.
At $\tau=0.002$~a.u., those combined restrictions raised the fixed-node
energy by $0.87(11)$~mHa on oxygen and $0.48(11)$~mHa on fluorine
relative to spin-unrestricted controls, and even after adding
semi-internal $2s$--$2p$ promotions capped fluorine remained
$1.76(9)$~mHa above the reference at zero time step. Second, within the
open $2p$ shell, promoting doubly occupied pairs into dressed $p'^2$ and
$s'^2$ virtuals lowered fluorine's fixed-node residual at
$\tau=0.002$~a.u.\ by $0.66(10)$ and $0.25(9)$~mHa respectively, and
adding the coupled open-shell promotions of Sec.~\ref{sec:pairs}
($2{,}348$ parameters) brings oxygen to $0.721(33)$~mHa (two readout
weights on oxygen stalled at their initial values under the optimiser's
step-size threshold, leaving a strict variational upper bound) and
fluorine to $0.912(34)$~mHa ($E=-99.732988(34)$~Ha). By contrast,
selected configuration interaction on oxygen still leaves $1.5(1)$~mHa
with $100{,}000$ determinants~\cite{giner2013}. Closed-shell neon,
needing no spin-polarised doubling, reaches $0.705(36)$~mHa
($E=-128.936895(36)$~Ha) at zero time step in electron-by-electron
\textsc{casino} DMC with $1{,}138$ parameters. Relative to the standard
atomic reference set of Table~\ref{tab:lit}, every atom from beryllium
to neon thus lies below the one-millihartree mark, with fluorine the
closest to the threshold ($0.09(3)$~mHa below $1$~mHa under the
three-step linear fit and $0.927(26)$~mHa unextrapolated at
$\tau=0.0005$~a.u.; see Appendix~\ref{app:ladders} for time-step and
empirical-reference sensitivity).

\section{Computational cost}
\label{sec:cost}

\begin{table*}[t]
\caption{Relative per-pass DMC evaluation cost in \textsc{casino}
($\tau=0.002$~a.u., normalised to single-determinant Slater-Jastrow)
comparing Slater-Jastrow (SJ), inhomogeneous coordinate backflow
(SJ-BF)~\cite{lopezrios2006}, a single dressed determinant ($K=1$), and
the dressed determinant with tied valence-pair promotions (the
$7$-determinant $2s,2p\to s'$ pair wave function on neon for the
relative ratio; the $16$-determinant $2s,2p\to s',p'$ production ladder
ran at $653$~walker-steps\,s$^{-1}$ per core on the $64$-core
workstation), alongside representative wall-clock DMC runtimes.}
\label{tab:cost}
\begin{ruledtabular}
\begin{tabular}{lrrrrl}
system & SJ & SJ-BF & dressed ($K=1$) & + pairs & representative wall time \\
\hline
Be ($N=4$)     & $1.0$ & $2.0$ & $3.9$  & $4.2$  & $35$~min, 8-core notebook ($\pm 0.023$~mHa, $\tau=0.002$) \\
C ($N=6$)      & $1.0$ & $2.9$ & $8.9$  & $12$   & $67$~min, 16-core desktop ($\pm 0.024$~mHa, $\tau=0.002$) \\
Ne ($N=10$)    & $1.0$ & $3.1$ & $49$   & $56$   & $62$~h, 64-core workstation ($\tau\to 0$ ladder, $\pm 0.036$~mHa) \\
Li$_2$ ($N=6$) & $1.0$ & $2.9$ & $5.9$  & $7.2$  & $24$~h, 64-core workstation ($\tau\to 0$ ladder, $\pm 0.03$~mHa) \\
\end{tabular}
\end{ruledtabular}
\end{table*}

Accuracy in a Monte Carlo trial function matters in practice only beside
the computer time needed to optimise and sample it. During
single-electron moves, caching unchanged ordered-pair contributions
updates the dressed matrix in $O(N)$ operations per channel (halving the
per-step DMC cost on neon and Be$_2$ relative to naive re-evaluation)
before refactorising the $N\times N$ reference matrix in $O(N^3)$
operations, giving $O(N^4)$ scaling per $N$-electron pass as in
coordinate backflow, while Eqs.~(\ref{eq:minor2})--(\ref{eq:xderiv})
evaluate all pair-promoted determinants and their Laplacians from that
single inverse (adding $8$ to $35$ per cent over $K=1$ across
Table~\ref{tab:cost}). Per-pass dressed-orbital DMC therefore runs at
roughly two to four times the cost of standard inhomogeneous coordinate
backflow for $N\le 6$, rising to sixteen to eighteen times at $N=10$
where more valence pair channels are active (Table~\ref{tab:cost}).
Variational \textsc{spring} optimisation required $105$ to $110$
core-hours per $6{,}000$-step chain on $2{,}348$-parameter oxygen and
fluorine ($5$ to $7$~hours on a $20$-core workstation) and $378$
core-hours in total across all three three-stage starts on Li$_2$. In
fixed-node DMC, walking beryllium to $\pm 0.023$~mHa at
$\tau=0.002$~a.u.\ (including VMC generation and equilibration) took
$34.5$~minutes on eight cores of a notebook; the complete four-atom
$\tau\to 0$ benchmark from beryllium to nitrogen ($88$ runs across both
branching windows) consumed $1{,}687$ core-hours; the $\tau\to 0$
ladders to $\pm 0.033$ to $0.036$~mHa required $2{,}839$ core-hours on
oxygen, $3{,}972$ on neon and $7{,}535$ across both branching cuts on
fluorine; and the full extrapolated DMC ladder on all-electron Li$_2$ to
$\pm 0.03$~mHa required $1{,}560$ core-hours (one day on a $64$-core
workstation).

I cannot give like-for-like wall times for deep neural-network VMC on
the same machines, not having a multi-GPU supercomputer or a private
electricity substation to hand, and neither Ref.~\cite{pfau2020} nor
Ref.~\cite{vonglehn2023} quotes per-atom wall times for the first row.
In their published protocols, FermiNet trained each system below $20$
electrons on eight V100 GPUs for $2\times 10^5$ iterations at batch size
$4{,}096$ (noting single-GPU training was possible with smaller batches,
as adopted in later architectures~\cite{gerard2022}, and quoting two
days on eight V100 GPUs for $16$-electron ethene)~\cite{pfau2020}, while
Psiformer ran $2\times 10^5$ iterations across $16$ to $64$ A100
GPUs~\cite{vonglehn2023}.

\section{Chemical bonding: \texorpdfstring{L\lowercase{i}H, L\lowercase{i}$_2$ and B\lowercase{e}$_2$}{LiH, Li2 and Be2}}
\label{sec:molecules}

\begin{table*}[t]
\caption{All-electron fixed-node DMC results for three diatomic
molecules extrapolated to zero time step in \textsc{casino}, showing
narrow ($\alpha=0.2$) / wide ($\alpha=1.0$) branching windows pooled
across independent optimisation starts (taking the larger of the
propagated error and the inter-start standard error). Energies for LiH
and Be$_2$ are given in mHa above the reference energies ($-8.0705473$ and
$-29.338901(10)$~Ha~\cite{tung2011,lesiuk2019}); for Li$_2$, total
energies are reported in Ha (standing $0.18(4)$ / $0.13(4)$~mHa above
the empirical non-relativistic reference
$-14.99493(1)$~Ha~\cite{puchalski2006,leroy2009}). The pair gain is
obtained by pooling the control-minus-pair energy differences across
matched optimisation starts, and therefore need not equal the difference
between the separately pooled energy means.}
\label{tab:mol}
\begin{ruledtabular}
\begin{tabular}{llllrrl}
molecule & $R$ (bohr) & trial form & params & dets ($K$) & fixed-node energy & pair gain (mHa) \\
\hline
LiH    & $3.015$ & dressed ($K=1$) & 1,149 &  1 & $0.103(31)$ / $0.092(15)$          & \\
       &         & + pair          & 1,273 &  4 & $0.098(15)$ / $0.102(20)$          & $0.007(30)$ / $-0.002(27)$ \\
\hline
Li$_2$ & $5.051$ & dressed ($K=1$) &   724 &  1 & $-14.994544(48)$ / $-14.994563(72)$ & \\
       &         & + pair          &   796 &  4 & $-14.994750(40)$ / $-14.994804(39)$ & $0.207(62)$ / $0.261(60)$ \\
\hline
Be$_2$ & $4.75$  & dressed ($K=1$) & 1,178 &  1 & $2.684(80)$ / $2.606(83)$          & \\
       &         & + pairs         & 1,387 & 16 & $0.765(79)$ / $0.615(122)$         & $1.909(100)$ / $1.941(145)$ \\
\end{tabular}
\end{ruledtabular}
\end{table*}

Applying the identical valence-pair prescription without modification to
three diatomic molecules spanning ionic-polar, covalent single-bond and
weak multireference bonding tests whether the atomic nodal physics
transfers across a chemical bond (Table~\ref{tab:mol}). Production walks
used a target population of $3{,}200$ walkers; auxiliary checks at $400$
walkers ($\tau=0.002$~a.u., $\alpha=0.2$) shifted the energy by
$-0.129(62)$~mHa on Li$_2$ and $-0.311(151)$~mHa on Be$_2$, opposite in
sign to standard positive population-control bias and indicating any
$1/W$-scaled residual at $3{,}200$ walkers is of order $0.05$~mHa in
magnitude. In heteropolar LiH ($R=3.015$~bohr), the single dressed
determinant ($1{,}149$ parameters) already stands just $0.10(2)$~mHa
above the non-relativistic ground-state energy (beside $0.05(1)$~mHa for
$668{,}128$-weight FermiNet and $0.011(4)$~mHa for $6.4$-million-weight
Psiformer VMC~\cite{pfau2020,vonglehn2023}). Because the polarised $\sigma$ bond
pair has no low-lying near-degenerate antibonding partner, adding the
four-determinant bond-pair promotion leaves the energy unchanged within
statistical noise (gain $0.00(2)$~mHa), providing a clean negative
control where static near-degeneracy is absent.

Homopolar Li$_2$ ($R=5.051$~bohr) exhibits the opposite regime, with
low-lying $\sigma_u$ antibonding and $\pi_u$ bonding orbitals competing
strongly with the $\sigma_g^2$ bond. Coordinate backflow on a single
determinant leaves a poor node here at
$-14.9918(4)$~Ha~\cite{lopezrios2006}. A single determinant of dressed
orbitals ($724$ parameters) drops $2.8(4)$~mHa below coordinate backflow
to $-14.99455(4)$~Ha ($0.38(4)$~mHa above the empirical non-relativistic
ground state $-14.99493(1)$~Ha~\cite{puchalski2006,leroy2009}), matching
on its own the full-valence eight-CSF Slater-Jastrow DMC benchmark of
$-14.99456(1)$~Ha~\cite{toulouse2008}. Adding the single bond-pair
promotion ($796$ parameters, four determinants) lowers the fixed-node
energy by a further $0.23(4)$~mHa to $-14.99478(3)$~Ha, just
$0.15(3)$~mHa above $-14.99493(1)$~Ha, matching FermiNet VMC
($-14.99475(1)$~Ha, $0.18(1)$~mHa above the same reference)~\cite{pfau2020} and
standing within $0.07(3)$~mHa of $6.4$-million-weight Psiformer
($-14.99485(2)$~Ha)~\cite{vonglehn2023}.

The beryllium dimer Be$_2$ ($R=4.75$~bohr) is a stringent test of
multireference nodal structure, binding two closed-subshell atoms whose
monomers already depend critically on $2s^2\to 2p^2$ pair mixing. While
a single dressed determinant ($1{,}178$ parameters) leaves $2.65(6)$~mHa
of fixed-node error above $-29.33890(1)$~Ha, the $16$-determinant
product of the two lone-pair promotions ($1{,}387$ parameters) lowers
the fixed-node energy by a pooled $1.92(7)$~mHa to $0.77(8)$ /
$0.62(12)$~mHa across the two branching windows ($0.75(10)$~mHa
averaging the three optimisation starts with inter-start scatter, well
below the $38$-CSF full-valence DMC energy of $-29.33736(2)$~Ha near
equilibrium~\cite{toulouse2008}; because the isolated beryllium monomers
carry $-0.01(2)$~mHa residual error, the $16$-determinant wave function
recovers $82(2)$ per cent of the tiny $4.19$~mHa well depth at this
geometry). For two separated fragments with trial states $D_A+t_A Q_A$
and $D_B+t_B Q_B$, reproducing the factorised product
$(D_A+t_A Q_A)(D_B+t_B Q_B)$ requires retaining the simultaneous
double-pair promotion $t_A t_B Q_A Q_B$ alongside the linear single-pair
terms. At a separation of $40$~bohr, the linear $7$-determinant sum
omitting those nine simultaneous terms lies $0.084(24)$~mHa above the
$16$-determinant pair product in variational energy, measuring the
truncation error of omitting simultaneous promotions in this separated
dimer (full size consistency additionally requires spatial decoupling of
the Jastrow and dressing cutoffs so that the dimer energy equals the sum
of independently optimised monomer energies, and this two-fragment check
does not establish how truncation scales with many correlated pairs).

\section{Conclusions}
\label{sec:concl}

Two concrete mechanisms account for almost the entire single-determinant
fixed-node error in first-row atoms and simple dimers. Populating both
off-diagonal spin blocks of a single $N\times N$ determinant with
orbital-specific two-body $s$ and $p$ channels breaks the topological
four-cell lower bound of spin-factored backflow, coupling opposite-spin
electrons directly at the nodal surface and recovering roughly nine
tenths of the missing nodal energy without evaluating shifted-orbital
Hessians. Promoting each doubly occupied valence pair into tied dressed
virtual columns supplies the remaining static pair-correlation shift via
small minors and their analytic traces from a single $N\times N$
inverse, with the modest evaluation overhead reported in
Table~\ref{tab:cost}. Together, $\sim 600$ to $2{,}350$ physically
interpretable parameters bring fixed-node DMC below $1$~mHa relative to
the standard atomic and molecular benchmarks across beryllium through
neon and LiH, Li$_2$ and Be$_2$ on laptop, desktop and workstation
hardware, at a tiny fraction of the parameter count and computational
outlay of multi-GPU neural-network supercomputer protocols. Extending
spin projection and linear
pair-sum scaling to multiply bonded molecules and periodic solids
defines the natural next step.

Why do two-electron matrix ingredients suffice to heal a
$(3N-1)$-dimensional nodal hypersurface? Expanding the dressed
determinant $\det C^{(0)} = \sum_{\pi\in S_N}\operatorname{sgn}(\pi)
\prod_{i=1}^N C_{i,\pi(i)}$ multiplies the pairwise responses of
Eq.~(\ref{eq:pairfn}) across all $N$ rows, chaining pair correlations
($1\leftrightarrow 2$, $2\leftrightarrow 3$, $\dots$) into
antisymmetrised three-, four- and $N$-electron nodal terms evaluated in
$O(N^3)$ operations per determinant from a single compact parameter
pool. Governed by a two-body Coulomb Hamiltonian rather than being
arbitrary functions on $\mathbb{R}^{3N}$, the ground-state nodal
surfaces that determine electronic energies do not exhibit the generic
high-dimensional complexity envisaged by Kohn's exponential
wall~\cite{kohn1999} across the atoms and chemical bonds up to ten
electrons examined here.

Throughout this work all dressing and pair-promotion parameters were
optimised by variational energy minimisation, whose Rayleigh-quotient
gradient differentiates interior amplitude and nodal boundary together
rather than differentiating the Dirichlet boundary-value energy
$E_{\mathrm{FN}}$ directly. In companion work~\cite{towler2026nodegrad},
reading the discontinuity of the fixed-node normal derivative directly
from the DMC walkers supplies the exact fixed-node energy gradient along
low-dimensional collective coordinates (such as valence-pair weights,
active-space orbital rotations and mean-field exchange fractions), both
forecasting how much nodal error is recoverable within a chosen variational
subspace and removing what variational optimisation leaves behind.

\section*{Data availability}
Per-time-step diffusion Monte Carlo energies and extrapolations
for all systems are given in Appendix~\ref{app:ladders}. The
calculations used a developer branch of the \textsc{casino} quantum
Monte Carlo software (distributed under an academic licence at
\url{https://vallico.net/casinoqmc}). The optimised trial wave-function
files, inputs and raw Monte Carlo outputs supporting this study are
available from the author upon reasonable request, and to reviewers.

\section*{Acknowledgments}
This research received no external funding. The author declares
no competing interests.

\appendix

\section{Per-time-step diffusion Monte Carlo energies}
\label{app:ladders}

Tables~\ref{tab:app_atoms} and~\ref{tab:app_mol} list the individual
fixed-node DMC energies at each finite time step $\tau$ together with
their inverse-variance-weighted linear extrapolations to $\tau\to 0$ and
goodness-of-fit $\chi^2$ statistics (one degree of freedom per
three-point line) underlying Tables~\ref{tab:atoms}, \ref{tab:lit}
and~\ref{tab:mol}.

For the first-row atoms (Table~\ref{tab:app_atoms}), all production
pair-promoted ladders (`+ pair' on Be--N, spin-unrestricted `+ pairs' on
O and F, and $2s,2p\to s',p'$ on Ne) were walked in \textsc{casino} using
four independent populations per $(\tau,\alpha)$ point (up to $22$
independent runs per point at the finest neon step), with each point's
uncertainty taken as the larger of the reblocked within-population
standard error and the inter-population scatter. The $K=1$ and
spin-tied capped rows of Table~\ref{tab:app_atoms} are the
configuration-move controls of Sec.~\ref{sec:method}. On carbon and neon,
where the $K=1$ controls were also walked at $\tau=0.004$~a.u.\
($2.310(65)$ / $2.259(64)$~mHa on carbon and $1.755(122)$ /
$1.397(200)$~mHa on neon), the zero-time-step line is fitted through the
three smallest steps $\tau\in\{0.002,0.001,0.0005\}$~a.u.\ to match the
pair-promoted ladders; beryllium's $K=1$ control used the four-step
ladder $\tau\in\{0.02,0.01,0.005,0.0025\}$~a.u.\ ($0.412(23)$,
$0.459(15)$, $0.471(17)$ and $0.443(13)$~mHa at $\alpha=0.2$,
$\chi^2=3.69$ on $2$ degrees of freedom; $0.379(17)$, $0.410(12)$,
$0.456(12)$ and $0.444(13)$~mHa at $\alpha=1.0$, $\chi^2=2.56$),
extrapolating to $0.462(13)$ / $0.463(11)$~mHa. Across the twelve
production pair-promoted three-step \textsc{casino} ladders in
Table~\ref{tab:app_atoms} (B--Ne), the linear-fit $\chi^2$ values sum to
$13.8$ on $12$ degrees of freedom ($p=0.31$), compatible overall with
linear time-step behaviour across $\tau\le 0.002$~a.u. Half of that
total $\chi^2$ ($4.16$ and $2.77$) comes from fluorine, where both
branching windows dip at $\tau=0.001$~a.u.\ before rising at
$\tau=0.0005$~a.u.; while the three-step linear fit ($0.912(34)$~mHa), a
flat six-point mean ($0.872(16)$~mHa) and the unextrapolated
$\tau=0.0005$~a.u.\ reading ($0.927(26)$~mHa) all lie below $1$~mHa
relative to Ref.~\cite{chakravorty1993}, a two-point linear fit through
$\tau\in\{0.001,0.0005\}$~a.u.\ alone gives $1.04(6)$~mHa (and shifting
to the revised empirical estimate of Refs.~\cite{chakravorty1996,giner2016}
adds $0.2$~mHa on fluorine and $0.7$~mHa on neon).

For the diatomic molecules (Table~\ref{tab:app_mol}), three independent
VMC optimisation starts were walked on LiH and Be$_2$ and two on Li$_2$
(the single-determinant function of the third failing the pre-walk
acceptance test; four independent $3{,}200$-walker DMC populations per
start, branching window $\alpha$ and time step
$\tau\in\{0.004,0.002,0.001\}$~a.u., omitting one population on LiH
start $s_2$, +~pair, $\alpha=1.0$, $\tau=0.004$~a.u.\ under the $5$~per
cent outlier-block filter). Each
start's three-step ladder is extrapolated linearly to $\tau\to 0$, and
for each branching window $\alpha$ the extrapolated intercepts are
pooled across starts by inverse-variance weighting, taking the larger of
the weighted error and the inter-start standard error of the mean to
form the entries of Table~\ref{tab:mol}.

\begin{table*}[t]
\caption{Per-time-step fixed-node DMC energies above reference (in mHa;
reference energies as in Table~\ref{tab:lit}) and weighted linear
extrapolations to $\tau\to 0$ across the first-row atoms, shown
separately for the narrow ($\alpha=0.2$) and wide ($\alpha=1.0$)
branching windows.}
\label{tab:app_atoms}
\begin{ruledtabular}
\begin{tabular}{lllrllllr}
atom & trial form & params & $\alpha$ & $\tau=0.002$ & $\tau=0.001$ & $\tau=0.0005$ & $\tau\to 0$ & $\chi^2$ \\
\hline
Be & + pair                        &   590 & $0.2$ & $0.024(10)$   & $0.006(10)$   &               & $-0.012(22)$  & \\
   &                               &       & $1.0$ & $-0.001(10)$  & $-0.001(13)$  &               & $-0.001(28)$  & \\
\hline
B  & + pair                        & 1,390 & $0.2$ & $0.063(24)$   & $0.103(21)$   & $0.077(22)$   & $0.097(27)$   & $1.31$ \\
   &                               &       & $1.0$ & $0.114(19)$   & $0.098(22)$   & $0.126(19)$   & $0.120(24)$   & $0.84$ \\
\hline
C  & dressed ($K=1$)               & 1,597 & $0.2$ & $2.306(51)$   & $2.333(68)$   & $2.319(74)$   & $2.335(85)$   & $0.05$ \\
   &                               &       & $1.0$ & $2.235(58)$   & $2.270(53)$   & $2.288(56)$   & $2.305(68)$   & $0.00$ \\
   & + pair                        & 1,390 & $0.2$ & $0.195(24)$   & $0.185(25)$   & $0.175(25)$   & $0.170(30)$   & $0.01$ \\
   &                               &       & $1.0$ & $0.163(28)$   & $0.199(25)$   & $0.185(28)$   & $0.205(34)$   & $0.43$ \\
\hline
N  & + pair                        & 1,390 & $0.2$ & $0.250(45)$   & $0.265(29)$   & $0.259(23)$   & $0.264(33)$   & $0.06$ \\
   &                               &       & $1.0$ & $0.253(30)$   & $0.270(35)$   & $0.315(33)$   & $0.324(40)$   & $0.33$ \\
\hline
O  & + pairs (spin-tied cap)       & 1,200 & $0.2$ & $1.655(120)$  & $1.776(120)$  &               & $1.898(268)$  & \\
   &                               &       & $1.0$ & $1.947(141)$  & $1.722(120)$  &               & $1.497(278)$  & \\
   & + pairs (spin-unrestricted)   & 2,348 & $0.2$ & $0.798(40)$   & $0.780(39)$   & $0.753(38)$   & $0.744(47)$   & $0.06$ \\
   &                               &       & $1.0$ & $0.703(37)$   & $0.714(43)$   & $0.695(36)$   & $0.699(45)$   & $0.10$ \\
\hline
F  & + pairs (spin-tied cap)       & 1,205 & $0.2$ & $1.401(97)$   & $1.661(101)$  & $1.491(95)$   & $1.613(118)$  & $2.60$ \\
   &                               &       & $1.0$ & $1.492(114)$  & $1.662(98)$   & $1.825(121)$  & $1.901(141)$  & $0.16$ \\
   & + pairs (spin-unrestricted)   & 2,348 & $0.2$ & $0.852(36)$   & $0.792(40)$   & $0.912(39)$   & $0.882(47)$   & $4.16$ \\
   &                               &       & $1.0$ & $0.879(64)$   & $0.832(43)$   & $0.941(35)$   & $0.942(50)$   & $2.77$ \\
\hline
Ne & dressed ($K=1$)               &   981 & $0.2$ & $1.795(82)$   & $1.901(134)$  & $1.996(125)$  & $2.048(147)$  & $0.03$ \\
   &                               &       & $1.0$ & $1.903(83)$   & $2.094(131)$  & $1.841(127)$  & $1.945(149)$  & $2.15$ \\
   & + pairs ($2s,2p\to s',p'$)    & 1,138 & $0.2$ & $0.679(42)$   & $0.707(41)$   & $0.671(42)$   & $0.684(51)$   & $0.41$ \\
   &                               &       & $1.0$ & $0.656(43)$   & $0.619(42)$   & $0.743(42)$   & $0.726(51)$   & $3.33$ \\
\end{tabular}
\end{ruledtabular}
\end{table*}

\begin{table*}[t]
\caption{Per-time-step all-electron fixed-node DMC energies across
independent VMC optimisation starts ($s_1,s_2,s_3$), weighted linear
extrapolations to $\tau\to 0$, and start-pooled zero-time-step intercepts
for LiH ($R=3.015$~bohr, in mHa above $-8.0705473$~Ha), Li$_2$
($R=5.051$~bohr, expressed as $E+14.99456$~Ha in mHa so that
$-0.190(40)$~mHa corresponds to $-14.994750(40)$~Ha in
Table~\ref{tab:mol}), and Be$_2$ ($R=4.75$~bohr, in mHa above
$-29.338901$~Ha).}
\label{tab:app_mol}
\footnotesize
\begin{ruledtabular}
\begin{tabular}{lllllllllr}
molecule & trial form & start & $\alpha$ & $\tau=0.004$ & $\tau=0.002$ & $\tau=0.001$ & start $\tau\to 0$ & pooled $\tau\to 0$ & $\chi^2$ \\
\hline
LiH    & dressed ($K=1$) & $s_1$ & $0.2$ & $0.0719(204)$ & $0.0704(209)$ & $0.1273(182)$ & $0.131(23)$  & $0.103(31)$  & $2.35$ \\
       &                 & $s_2$ & $0.2$ & $0.0674(287)$ & $0.1036(182)$ & $0.1235(277)$ & $0.141(32)$  &              & $0.00$ \\
       &                 & $s_3$ & $0.2$ & $0.1115(189)$ & $0.0837(290)$ & $0.0594(199)$ & $0.044(26)$  &              & $0.05$ \\
       &                 & $s_1$ & $1.0$ & $0.1383(256)$ & $0.1143(188)$ & $0.1019(177)$ & $0.090(24)$  & $0.092(15)$  & $0.00$ \\
       &                 & $s_2$ & $1.0$ & $0.0749(202)$ & $0.0773(232)$ & $0.1151(292)$ & $0.110(32)$  &              & $0.62$ \\
       &                 & $s_3$ & $1.0$ & $0.0740(278)$ & $0.0767(261)$ & $0.0806(184)$ & $0.082(25)$  &              & $0.00$ \\
       & + pair          & $s_1$ & $0.2$ & $0.0302(344)$ & $0.0144(217)$ & $0.0753(201)$ & $0.077(28)$  & $0.098(15)$  & $2.70$ \\
       &                 & $s_2$ & $0.2$ & $0.0779(339)$ & $0.0601(190)$ & $0.1190(185)$ & $0.120(26)$  &              & $3.19$ \\
       &                 & $s_3$ & $0.2$ & $0.0662(246)$ & $0.0852(284)$ & $0.0851(189)$ & $0.093(25)$  &              & $0.04$ \\
       &                 & $s_1$ & $1.0$ & $0.0229(405)$ & $0.0413(322)$ & $0.0715(394)$ & $0.079(47)$  & $0.102(20)$  & $0.10$ \\
       &                 & $s_2$ & $1.0$ & $0.0584(222)$ & $0.0992(191)$ & $0.0964(245)$ & $0.120(28)$  &              & $0.35$ \\
       &                 & $s_3$ & $1.0$ & $0.0842(208)$ & $0.0883(227)$ & $0.0815(378)$ & $0.087(37)$  &              & $0.03$ \\
\hline
Li$_2$ & dressed ($K=1$) & $s_1$ & $0.2$ & $+0.059(45)$  & $-0.015(61)$  & $+0.022(50)$  & $-0.010(62)$ & $+0.016(48)$ & $0.49$ \\
       &                 & $s_2$ & $0.2$ & $-0.056(47)$  & $+0.013(50)$  & $+0.009(72)$  & $+0.053(75)$ &              & $0.13$ \\
       &                 & $s_1$ & $1.0$ & $+0.149(84)$  & $+0.079(42)$  & $+0.110(48)$  & $+0.081(67)$ & $-0.003(72)$ & $0.54$ \\
       &                 & $s_2$ & $1.0$ & $+0.021(55)$  & $+0.043(49)$  & $-0.064(43)$  & $-0.063(56)$ &              & $1.74$ \\
       & + pair          & $s_1$ & $0.2$ & $-0.233(30)$  & $-0.210(41)$  & $-0.189(49)$  & $-0.178(54)$ & $-0.190(40)$ & $0.01$ \\
       &                 & $s_2$ & $0.2$ & $-0.139(60)$  & $-0.128(74)$  & $-0.194(42)$  & $-0.204(58)$ &              & $0.35$ \\
       &                 & $s_1$ & $1.0$ & $-0.224(31)$  & $-0.237(32)$  & $-0.217(45)$  & $-0.230(48)$ & $-0.244(39)$ & $0.15$ \\
       &                 & $s_2$ & $1.0$ & $-0.113(58)$  & $-0.183(48)$  & $-0.235(53)$  & $-0.269(65)$ &              & $0.03$ \\
\hline
Be$_2$ & dressed ($K=1$) & $s_1$ & $0.2$ & $2.811(125)$  & $2.565(146)$  & $2.837(114)$  & $2.757(147)$ & $2.684(80)$  & $2.39$ \\
       &                 & $s_2$ & $0.2$ & $2.658(106)$  & $2.658(171)$  & $2.724(113)$  & $2.734(145)$ &              & $0.05$ \\
       &                 & $s_3$ & $0.2$ & $2.893(101)$  & $2.674(106)$  & $2.702(101)$  & $2.595(125)$ &              & $0.49$ \\
       &                 & $s_1$ & $1.0$ & $2.943(114)$  & $2.669(114)$  & $2.849(108)$  & $2.722(134)$ & $2.606(83)$  & $2.29$ \\
       &                 & $s_2$ & $1.0$ & $2.842(130)$  & $2.690(171)$  & $2.622(105)$  & $2.547(140)$ &              & $0.00$ \\
       &                 & $s_3$ & $1.0$ & $2.945(251)$  & $2.753(100)$  & $2.620(105)$  & $2.515(162)$ &              & $0.03$ \\
       & + pairs         & $s_1$ & $0.2$ & $0.772(74)$   & $0.885(132)$  & $0.737(86)$   & $0.764(110)$ & $0.765(79)$  & $0.88$ \\
       &                 & $s_2$ & $0.2$ & $0.986(76)$   & $0.873(82)$   & $1.050(115)$  & $0.940(122)$ &              & $1.82$ \\
       &                 & $s_3$ & $0.2$ & $0.517(67)$   & $0.645(74)$   & $0.603(76)$   & $0.670(90)$  &              & $0.59$ \\
       &                 & $s_1$ & $1.0$ & $0.649(77)$   & $0.511(98)$   & $0.697(83)$   & $0.643(103)$ & $0.615(122)$ & $2.17$ \\
       &                 & $s_2$ & $1.0$ & $1.069(138)$  & $0.991(152)$  & $0.984(162)$  & $0.944(191)$ &              & $0.01$ \\
       &                 & $s_3$ & $1.0$ & $0.694(67)$   & $0.510(69)$   & $0.625(67)$   & $0.535(83)$  &              & $2.61$ \\
\end{tabular}
\end{ruledtabular}
\end{table*}

\bibliography{refs}

\end{document}